\documentclass[conference]{IEEEtran}
\usepackage{cite,amsmath,amssymb,graphicx,booktabs,microtype,xcolor,float}
\graphicspath{{figures/}}
\newcommand{\method}{ROI-TransUNet}

\usepackage{cite,amsmath,amssymb,graphicx,booktabs,microtype,xcolor,float}
\usepackage{dblfloatfix}

\usepackage[colorlinks=true, urlcolor=blue]{hyperref}
\usepackage[switch]{lineno} 
\usepackage{soul}
\sethlcolor{yellow}
\newif\ifmarked \markedfalse   
\newcommand{\revise}[1]{\ifmarked\hl{#1}\else#1\fi}


\newcommand\blfootnote[1]{%
  \begingroup
  \renewcommand\thefootnote{}\footnote{#1}%
  \addtocounter{footnote}{-1}%
  \endgroup
}

\title{\fontsize{16}{19}\selectfont\bfseries Soft ROI Refinement for Small-Structure Segmentation in Fetal Cardiac Ultrasound}

\author{
\IEEEauthorblockN{Rui Wang, Camilla Fazi, and Netzahualcoyotl Hernandez-Cruz}
}

\begin{document}
\maketitle
\begin{abstract}
Segmentation of small anatomical structures in fetal cardiac ultrasound is challenging due to speckle noise, weak boundaries, and large differences in anatomical scale. In this paper, we propose the \method{} framework, driven by a soft region-of-interest (ROI) refinement branch, to serve as decoder-side residual capacity for a small set of weak structures, thereby improving their segmentation without degrading the shared path. The refinement branch uses decoder features, projected image features, and coarse probabilities to localize the weakest structures, then refines their logits with zero-initialized residual heads. We used $1,000$ images from the FETUS $2026$ Challenge dataset. Our clinical team excluded $106$ low-quality images, and the remaining $894$ were split into three sets: $626$ for training, $89$ for validation, and $179$ for testing. \method{} reached a Dice Score of $0.8007\pm0.0053$; $4.79\%$ higher than the baseline ($95\%$ confidence interval) across five training seeds. Recall and precision increased by $4.72\%$ and $3.26\%$, respectively. Boundary Dice increased by $6.45\%$, while HD95 and ASSD decreased by $1.92$ and $0.65$ pixels. \revise{A tuned control without the ROI branch reaches $0.7976$ Dice; the branch adds only $+0.0032$ Dice ($p=0.40$), so most of the gain comes from the tuned configuration.} These results support the notion that soft decoder-side ROI refinement offers a strategy for small-structure segmentation. Code is available at: \textcolor{blue}{\url{https://github.com/Ru1Wang05/Soft_ROI_Refinement}}
\end{abstract}
\vspace{6pt}


\section{Introduction}
Fetal echocardiography is a primary ultrasound screening modality in prenatal care, requiring extensive operator expertise to detect subtle cardiac anomalies~\cite{dalberti2025}. It provides views of chambers, outflow tracts, and great vessels, but small vessels can have weak or interrupted boundaries. A segmentation model must recover these structures while limiting false-positive expansion~\cite{hernandez2025review,HERNANDEZCRUZ2024100075,10.1007/978-981-92-3538-4_25,https://doi.org/10.1002/uog.26499,https://doi.org/10.1002/uog.27886}. This becomes challenging when a shared representation must accommodate both large and small anatomical structures.

\blfootnote{Research supported by the Research Development Fund Grant No. RDF-25-01-076. 

Rui Wang is with the Academy of Artificial Intelligence and Advanced Technology, Xi'an Jiaotong-Liverpool University, Suzhou, China. 

Camilla Fazi is with the Department of Neurosciences, Psychology, Drug Research and Child Health, University of Florence, Florence, Italy, and the Division of Neonatology, Careggi University Hospital of Florence, Florence, Italy. 

Netzahualcoyotl Hernandez-Cruz is with the Academy of Artificial Intelligence and Advanced Technology, Xi'an Jiaotong-Liverpool University, Suzhou, China (corresponding author; e-mail: n.hernandezcruz@xjtlu.edu.cn).}

The TransUNet architecture combines convolutional features, Transformer context, and a U-shaped decoder~\cite{chen2021}; its shared segmentation head offers a useful foundation for studying targeted local refinement. Since the gradients of the pixel-level loss are mainly dominated by the largest structure (the large chambers), the small structures (blood vessels) receive a diluted training signal at this shared head. A method comparison, therefore, needs a matched baseline, repeated training, and evaluation of both overlap and boundary behavior. Our paper's contribution is \method{}, a segmentation method that couples a TransUNet backbone with a soft decoder-side ROI refinement branch that uses decoder features, image features, coarse predictions, and incorporates a lightweight ROI refinement component that reserves residual capacity for the weakest structures while leaving the shared segmentation path intact.

\section{Related Work}
Existing encoder-decoder segmentation methods use different mechanisms to strengthen feature extraction and fusion, yet they converge on the same output design: a single shared segmentation head. For example, U-Net combines multiscale features with skip connections and recovers local detail even from a few training images~\cite{ronneberger2015}, but its receptive field is limited: global context stays implicit, and thin weakly bounded vessels can be smoothed away by the shared decoder. Attention U-Net~\cite{oktay2018} and UNet++~\cite{zhou2018} refine skip connections but still read out via a single shared head. Both still read out through one shared head, so no capacity is reserved for anatomically weak classes. TransUNet adds Transformer self-attention over convolutional features with a U-shaped decoder~\cite{chen2021}. Its remaining weakness for this task lies in that same shared head, under which large chambers dominate the objective, and few-pixel structures receive no dedicated output capacity.

Other methods, like Swin-Unet, replace the convolutional encoder with a hierarchical shifted-window Transformer and achieve strong accuracy with a small decoder~\cite{cao2021}, but performance is coupled to a single global backbone: errors on small structures cannot be corrected locally. nnU-Net derives its preprocessing, architecture, and training plans automatically and is a strong community benchmark~\cite{isensee2021}; however, its gains are configuration-driven, which complicates architectural attribution, and it likewise offers no class-targeted refinement path.

Motivated by these observations, we hypothesize that reserving decoder-side residual capacity for a small set of weak structures improves segmentation of these structures without degrading the shared path. 

\begin{figure*}[!t]
\includegraphics[trim={2.5cm 1cm 1.7cm 1.5cm},clip,width=\textwidth]{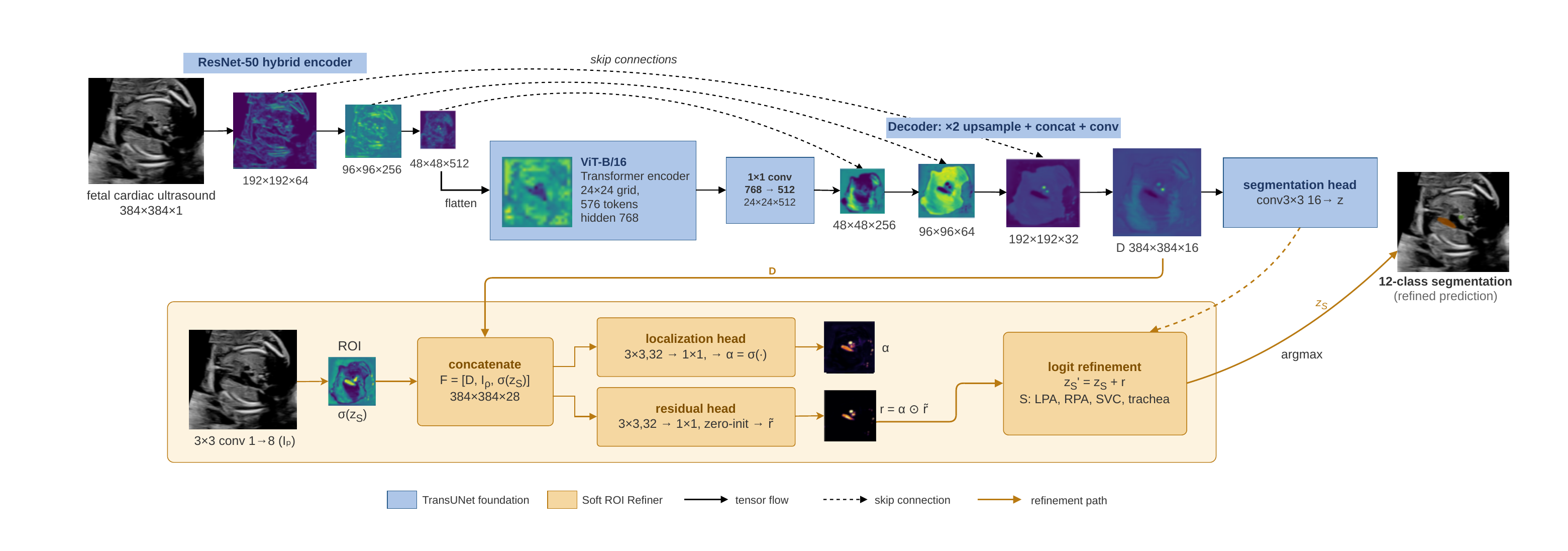}
\caption{The blue path represents the TransUNet architecture backbone, consisting of a ResNet-50 encoder, a ViT context-fusion module, and a decoder, which processes the input image and produces coarse class logits via a segmentation head. The yellow path represents the ROI branch, which receives the decoder features, the projected image, and the coarse predictions for the target classes, outputs a gated residual that is added to the corresponding logits, and then argmaxes the refined class scores into the final segmentation prediction.}
\label{fig:method}
\end{figure*}

\section{Method}
To evaluate our hypothesis, we developed \method{}, \revise{which couples a ROI Refiner (a soft, decoder-side residual branch) with a tuned training configuration.} As shown in Fig.~\ref{fig:method}, \revise{the proposed ROI branch receives the decoder feature, the projected image, and the coarse predictions of the target classes, and returns a gated residual that corrects only the selected logits before the argmax.}  In all comparisons, \method{} is evaluated as a single method comprising the branch, the corrected foreground-Dice objective, ImageNet-21K initialization, and a 384-pixel, 70-epoch schedule.


The backbone is an R50-ViT-B/16 TransUNet operating on grayscale images, and the output assigns each pixel to the background or one of $11$ anatomical classes. The ResNet-50 encoder progressively compresses the $384\times384$ input into multi-scale features, 
which are flattened into $576$ tokens and processed by a 12-layer ViT-B/16 that fuses global context; a $1\times1$ convolution restores the resulting tokens to a $24\times24\times512$ feature map, and the decoder repeats $\times2$ upsampling, concatenation with the corresponding skip connections (three in total) and convolution to recover resolution, producing the final 16-channel decoder feature $D\in\mathbb R^{16\times H\times W}$. A 12-channel segmentation head then maps $D$ to the coarse logits $z\in\mathbb R^{12\times H\times W}$ via a $3\times3$ convolution. The baseline objective is
\begin{equation}
\mathcal L_{\rm seg}=0.2\mathcal L_{\rm CE}+0.8\mathcal L_{\rm FG\text{-}Dice}
\end{equation}
where foreground Dice is averaged over $11$ classes. 

The Soft ROI Refiner is a branch attached to the decoder output. A $3\times3$ convolution, followed by batch normalization and ReLU, converts the grayscale image into an 8-channel feature map $I_p$. 
With the selected channel set $S$, the branch input concatenates three sources of information,
\begin{equation}
F=[D,I_p,\sigma(z_S)]\in\mathbb R^{28\times H\times W}
\end{equation}
Separate localization and residual heads each apply the same ``conv, BN, ReLU'' block ($28\rightarrow32$ channels) followed by a $1\times1$ four-channel output layer:
\begin{equation}
\alpha=\sigma(h_{\rm loc}(F)),\qquad r=\alpha\odot h_{\rm res}(F)
\end{equation}
The residual output layer is zero-initialized, and the fixed refinement scale is $1$:
\begin{equation}
z'_S=z_S+r,\qquad z'_{\bar S}=z_{\bar S}
\end{equation}
\revise{The refinement $z'_S=z_S+r$ adds a residual only to the target-class logits; the remaining logits receive no correction. With zero initialization, the branch starts as an identity mapping, and the correction is learned gradually. It does not freeze the non-target predictions: pixel labels are determined by argmax over all 12 channels, so boundary pixels can flip as the target scores change, and joint training keeps all logits evolving.}

The full training objective is
\begin{equation}
\mathcal L=\mathcal L_{\rm seg}+0.2\mathcal L_{\rm loc}
\end{equation}
where $\mathcal L_{\rm seg}$ is the objective defined in the previous subsection, and the localization term $\mathcal L_{\rm loc}$ serves as an auxiliary supervision weighted by $0.2$. $\mathcal L_{\rm loc}$ is a binary cross-entropy computed directly on logits between the predicted localization maps and the binary ground-truth mask of each of the targets, measuring whether the branch points to the true location of each structure. Because each target occupies only a small fraction of an image, pixels belonging to the target receive a positive weight of two, preventing the overwhelmingly more abundant background pixels from dominating the loss and suppressing small structures.

\section{Experiments}
\subsection{Dataset and Protocol}
We used the FETUS $2026$ Challenge (FETUS) dataset, the first large-scale, multi-center, multi-device dataset for fetal echocardiography segmentation and classification. \revise{The dataset also includes a subset of images derived from the publicly available FOCUS dataset}~\cite{songxiong2025focus}. It comprises $2,800$ training images with annotations covering $14$ anatomical structures and $7$ congenital heart defect (CHD) categories. Images were acquired across clinical centers with multiple ultrasound systems (e.g., GE Voluson E10 and Philips Affiniti $70$), and thus capture real-world imaging variability (e.g., motion artifacts, speckle noise) on patients ($>$$18$ years old) in their second and early third trimester of gestation. The images span four fetal ultrasound standard views: four-chamber view (4CHV), left ventricular outflow tract (LVOT), right ventricular outflow tract (RVOT), and three-vessel trachea (3VTV).

 \revise{To support our study's objectives, we enriched the FETUS dataset with anatomical segmentation masks. Due to the time required for expert annotation, $1,000$ of the $2,800$ images were randomly sampled with a fixed seed ($42$) prior to annotation.} Data annotation was conducted by one gynecologist with more than $5$ years of experience in fetal ultrasound and one pediatrician with $7$ years of clinical and cardiological experience, including fetal cardiac imaging. \revise{After a joint induction session to agree on the segmentation targets and labeling conventions, the two experts independently annotated separate image subsets.} \revise{They excluded $106$ images whose anatomical structures could not be reliably identified owing to poor image quality from acoustic shadowing, yielding $894$ annotated images, split into $626$/$89$/$179$ training/validation/test sets with no image overlap.} The training split comprises $257$ 4CHV, $103$ LVOT, $117$ RVOT, and $149$ 3VTV images; the test split comprises $73$, $30$, $34$, and $42$, respectively. \revise{The foreground classes are the ascending aorta (AAo), descending aorta (DAo), left atrium (LA), left ventricle (LV), right atrium (RA), right ventricle (RV), main pulmonary artery (MPA), left pulmonary artery (LPA), right pulmonary artery (RPA), superior vena cava (SVC), and trachea; the remaining class is background (BG).} Checkpoints are selected by validation Dice. As the FETUS dataset does not pair images with patient identifiers, 
 we qualitatively verified that no images from the same fetus are shared across the data splits.  \revise{The ethical approval number for conducting research involving secondary data is ER-LRR-11000211520260102175518.} Throughout, we refer to the LPA, RPA, SVC, and trachea as small structures: when present, each occupies on average less than $0.5\%$ of the area, compared with more than $1\%$ for each of the four cardiac chambers.

\subsection{Implementation}\label{sec:impl}
\method{} uses $70$ epochs, batch size $4$, SGD with initial learning rate $0.01$, momentum $0.9$, weight decay $10^{-4}$, and polynomial learning-rate decay with power $0.9$. ImageNet-21K weights initialize R50-ViT-B/16. Validation occurs every two epochs; evaluation uses the best validation Dice checkpoint rather than the last epoch's. 

Training uses the recorded augmentation: random rotations by multiples of $90^\circ$ and flips, or a random rotation from $-20^\circ$ to $19^\circ$. Image resizing uses cubic interpolation, and labels use nearest-neighbor interpolation. The same augmentation is applied to every configuration to avoid confounding the comparisons. Configurations specify one CUDA GPU and four data-loader workers. Training was performed on an NVIDIA A800 with $80$ GB of PCIe memory.

The baseline, corrected-Dice, and ImageNet-21K controls use $224\times224$ inputs and $50$ epochs; the corrected-Dice control has no pretraining, whereas the ImageNet-21K control uses the uncorrected Dice. The proposed method combines the ROI branch with corrected Dice, ImageNet-21K pretraining, and the 384-pixel/70-epoch setting. Because resolution, training duration, and the branch are introduced together, the controls quantify the contribution of configuration groups rather than the isolated causal effects of every individual setting. \revise{To isolate the ROI branch itself, we additionally train a tuned control, which uses the full proposed configuration (corrected Dice, ImageNet-21K pretraining, and the 384-pixel/70-epoch schedule) and is trained with the same five seeds, from which only the ROI branch is removed.}

Four comparator baselines (U-Net, Attention U-Net, UNet++, and Swin-Unet) are trained and evaluated under the same 384-pixel protocol, data pipeline, loss, seeds, and validation-based checkpoint selection; only the network architecture differs. The three CNN baselines share \method{}'s 70-epoch SGD schedule and use an ImageNet-1K ResNet-50 encoder whose first convolution is adapted to grayscale input by averaging the pretrained RGB kernels. Swin-Unet uses the official Swin-T backbone with a window size of $6$, ensuring that the feature map size at each encoder stage ($96$, $48$, $24$, and $12$ for a 384-pixel input) is divisible by the window size. Its encoder is initialized from the Swin-T ImageNet checkpoint, with only the window-size-dependent positional biases re-initialized. Because the shared schedule does not converge for this pure Transformer (best validation Dice $0.41$ across three optimization recipes), Swin-Unet alone follows its original AdamW recipe ($10^{-3}$ learning rate, $0.05$ weight decay, two-epoch linear warmup) for $140$ epochs, and its converged scores are reported.

\subsection{Metrics and Statistical Analysis}
The primary evaluation scores every test image together with each target structure, giving $815$ image-class pairs in total. Missed structures receive zero overlap scores. Boundary Dice uses a two-pixel tolerance. HD95 and ASSD measure the distance between the predicted and the ground-truth surface in pixels, since physical pixel spacing is unavailable. They are computed only where the structure was detected, and the detection rate is reported alongside so that this conditioning remains visible.

We report the sample mean and SD across the five training seeds on the same fixed test set. Paired differences are computed between methods trained with the same seed. Two-sided $95\%$ Student-$t$ intervals have four degrees of freedom; two-sided paired $t$ tests are exploratory and unadjusted for multiple metrics. These intervals describe training variability, not patient-level sampling uncertainty or external generalization.

\begin{table*}[!b]
\setcounter{table}{1}
\caption{Comparison of results on the test split over five seeds. Bold marks the numerically best mean per column.}
\label{tab:sota}\centering\small
\begin{tabular}{llccc}
\toprule
Method & Family & Dice & IoU & Boundary Dice \\
\midrule
U-Net (R50)~\cite{ronneberger2015} & CNN encoder-decoder & $0.7576\pm0.0051$ & $0.6476\pm0.0048$ & $0.4623\pm0.0032$\\
Attention U-Net (R50)~\cite{oktay2018} & CNN + attention gates & $0.7563\pm0.0096$ & $0.6459\pm0.0077$ & $0.4584\pm0.0022$\\
UNet++ (R50)~\cite{zhou2018} & CNN + nested skips & $0.7537\pm0.0033$ & $0.6445\pm0.0023$ & $0.4641\pm0.0050$\\
Swin-Unet~\cite{cao2021} & Hierarchical Transformer & $0.3638\pm0.0243$ & $0.2577\pm0.0201$ & $0.1768\pm0.0119$\\
\midrule
TransUNet (ImageNet-21K baseline) & Hybrid CNN-Transformer & $0.7528\pm0.0099$ & $0.6364\pm0.0109$ & $0.4302\pm0.013$\\
\method{} & Hybrid + soft ROI branch & $\mathbf{0.8007\pm0.0053}$ & $\mathbf{0.6924\pm0.0063}$ & $\mathbf{0.4947\pm0.0078}$\\
\bottomrule
\end{tabular}
\end{table*}

\section{Results}
Results suggest that each component of \method{} contributes to the final accuracy (Table~\ref{tab:stages}): corrected foreground Dice (CD), ImageNet-21K initialization (IN21K), the tuned 384-pixel/70-epoch schedule (Sch.), and the soft ROI refinement branch (ROI). Corrected Dice raises the baseline mean by $0.0069$, and ImageNet-21K pretraining raises it by $0.0671$. \revise{The tuned schedule raises the pretrained mean by a further $0.0448$, and adding the ROI branch raises it by $0.0032$ (paired $p=0.40$), so the tuned configuration contributes the majority of the aggregate gain.}

\begin{table}[H]
\setcounter{table}{0}
\caption{Ablation over training components on the test split (mean$\pm$SD over five seeds). A check mark indicates that the component is used; rows are sorted by Dice.}
\label{tab:stages}\centering\footnotesize
\setlength{\tabcolsep}{3pt}
\begin{tabular}{@{}cccccc@{}}
\toprule
CD & IN21K & Sch. & ROI & Dice & IoU\\
\midrule
-- & -- & -- & \checkmark & $0.6843\pm0.0133$ & $0.5714\pm0.0125$\\
-- & -- & -- & -- & $0.6857\pm0.0244$ & $0.5732\pm0.0212$\\
\checkmark & -- & -- & \checkmark & $0.6875\pm0.0063$ & $0.5742\pm0.0074$\\
\checkmark & -- & -- & -- & $0.6926\pm0.0116$ & $0.5783\pm0.0134$\\
-- & \checkmark & -- & \checkmark & $0.7483\pm0.0106$ & $0.6343\pm0.0091$\\
\checkmark & \checkmark & -- & \checkmark & $0.7498\pm0.0058$ & $0.6350\pm0.0057$\\
-- & \checkmark & -- & -- & $0.7528\pm0.0099$ & $0.6364\pm0.0109$\\
\checkmark & \checkmark & -- & -- & $0.7546\pm0.0055$ & $0.6396\pm0.0051$\\
-- & -- & \checkmark & -- & $0.7622\pm0.0079$ & $0.6531\pm0.0067$\\
\checkmark & -- & \checkmark & \checkmark & $0.7625\pm0.0061$ & $0.6539\pm0.0058$\\
\checkmark & -- & \checkmark & -- & $0.7639\pm0.0100$ & $0.6555\pm0.0107$\\
-- & -- & \checkmark & \checkmark & $0.7708\pm0.0120$ & $0.6619\pm0.0119$\\
-- & \checkmark & \checkmark & -- & $0.7948\pm0.0042$ & $0.6872\pm0.0049$\\
-- & \checkmark & \checkmark & \checkmark & $0.7970\pm0.0044$ & $0.6892\pm0.0061$\\
\checkmark & \checkmark & \checkmark & -- & $0.7976\pm0.0050$ & $0.6894\pm0.0058$\\
\checkmark & \checkmark & \checkmark & \checkmark & $0.8007\pm0.0053$ & $0.6924\pm0.0063$\\
\bottomrule
\end{tabular}
\end{table}



\subsection{Comparison with Established Architectures}

Table~\ref{tab:sota} compares \method{} with the ImageNet-21K TransUNet baseline and four established architectures under the same 384-pixel protocol, loss, and seeds (except that the TransUNet baseline keeps its 224-pixel schedule and Swin-Unet its original AdamW recipe), spanning the CNN encoder-decoder family (U-Net, Attention U-Net, UNet++) and the pure Transformer (Swin-Unet). nnU-Net~\cite{isensee2021} is discussed only qualitatively because its automated configuration does not isolate architectural differences. Related fetal ultrasound methods~\cite{wong2021,nurmaini2021} use different label sets and protocols, so their scores are not directly comparable.

\method{} exceeds every CNN baseline on Dice (by $0.0431$ over U-Net, $0.0444$ over Attention U-Net, and $0.0470$ over UNet++; paired two-sided $t$ tests, all $p\le0.007$), and exceeds the TransUNet baseline by $0.0480$ of Dice ($p<0.001$). Boundary Dice is statistically indistinguishable among the three CNN models, and \method{} exceeds the TransUNet baseline by $6.45$ points ($p<0.001$). Swin-Unet collapses to $0.3638$ Dice at $0.9060$ detection, consistent with the capacity-data mismatch of a 29M-parameter pure Transformer on a 626-image training split with small target structures; it is reported for completeness only.

\subsection{Matched ROI Comparison}
Compared with the pretrained TransUNet baseline, \method{} improves all aggregate metrics (Table III): paired Dice $+0.0480$ ($p<0.001$), IoU $+0.056$ points and recall $+0.0472$ points ($p\le0.003$), and precision $+3.26$ points ($p=0.023$)---so the gain is not a recall-for-precision trade-off. 

\begin{table}[H]
\setcounter{table}{2}
\caption{Test performance comparison between the baseline, the tuned control, and \method{} over five seeds. The tuned control column is added in this revision.}
\label{tab:main}\centering\small
\setlength{\tabcolsep}{2pt}
\begin{tabular}{lccc}\toprule
Metric & TransUNet (IN-21K) & {Tuned control} & ROI-TransUNet\\\midrule
Dice& $0.7528\pm0.0099$ & {$0.7976\pm0.0050$} & $0.8007\pm0.0053$\\
IoU& $0.6364\pm0.0109$ & {$0.6894\pm0.0058$} & $0.6924\pm0.0063$\\
Recall& $0.7591\pm0.0187$ & {$0.7971\pm0.0105$} & $0.8064\pm0.0093$\\
Precision& $0.7951\pm0.0159$ & {$0.8319\pm0.0110$} & $0.8277\pm0.0115$\\
Boundary Dice& $0.4302\pm0.0113$ & {$0.4937\pm0.0073$} & $0.4947\pm0.0078$\\
HD95 (px) & $12.53\pm1.08$ & {$10.44\pm0.86$} & $10.61\pm0.52$\\
ASSD (px) & $4.38\pm0.33$ & {$3.70\pm0.31$} & $3.73\pm0.20$\\
Detection& $0.9723\pm0.0082$ & {$0.9836\pm0.0025$} & $0.9858\pm0.0025$\\\bottomrule
\end{tabular}
\end{table}

\begin{figure}[H]
\centering\includegraphics[trim={0.1cm 0.5cm 0.17cm 0.3cm},clip,width=0.9\columnwidth]{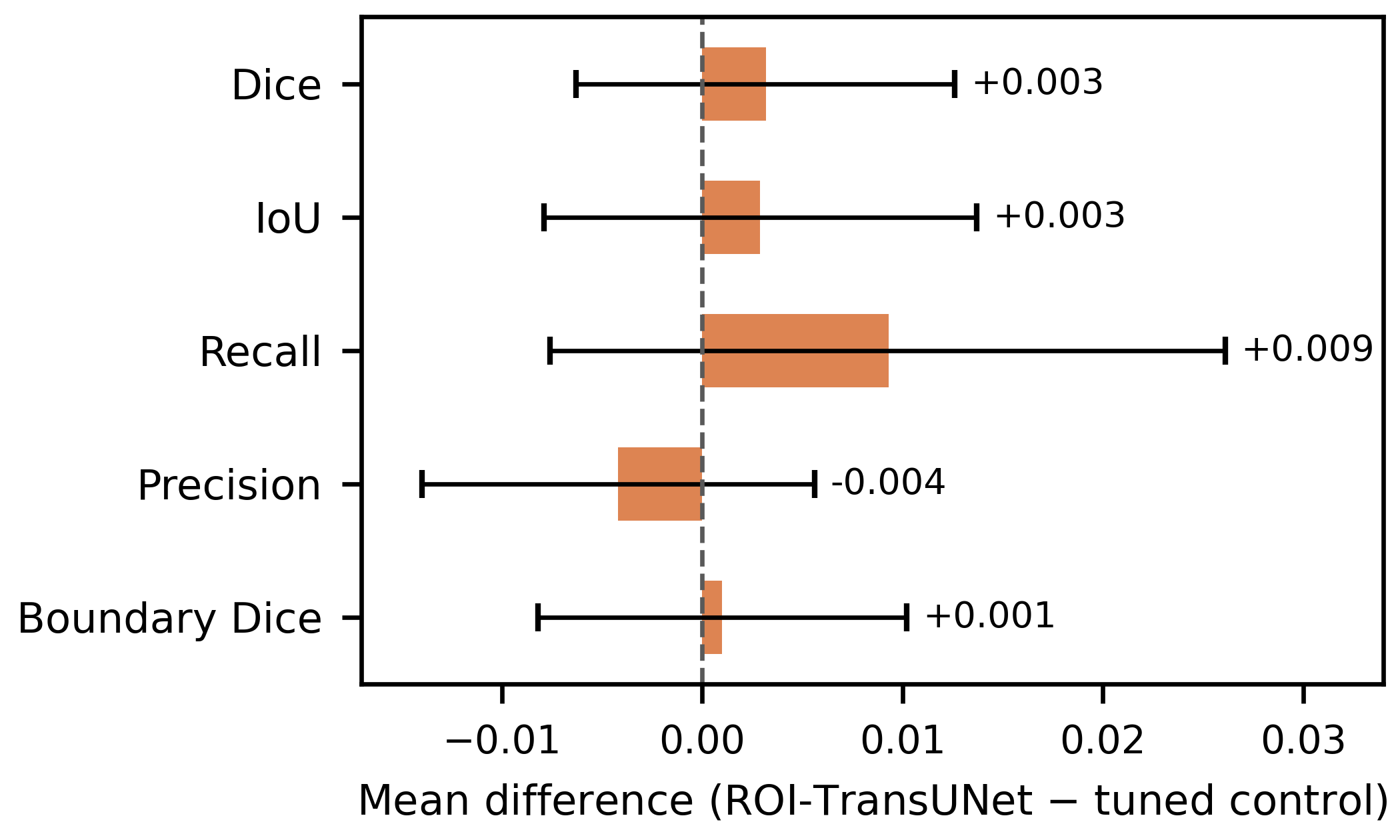}
\caption{Mean \revise{differences relative to the tuned control}. The bar plots illustrate the five-seed paired means, whereas the whiskers show the results from the two-sided $95\%$ Student-t intervals.}
\label{fig:paired}
\end{figure}

Fig.~\ref{fig:paired} displays the paired differences relative to the tuned control, including their variability across seeds.

Table~\ref{tab:perclass} \revise{reports the per-class results: the four targeted structures improve Boundary Dice (mean $+0.72$ points) without a consistent Dice gain, and all changes remain within seed-level variability.}

\begin{table}[H]
\setcounter{table}{3}
\caption{Per-class results on the test split (three-seed means). $\Delta$ is \method{} minus the tuned control in percentage points; $\star$ marks the four targeted structures. Class abbreviations are defined in the Dataset and Protocol subsection.}
\label{tab:perclass}\centering\footnotesize
\setlength{\tabcolsep}{2.5pt}
\begin{tabular}{lccccc}
\toprule
 & \multicolumn{2}{c}{Dice (\%)} & \multicolumn{3}{c}{Boundary Dice (\%)}\\
\cmidrule(lr){2-3}\cmidrule(lr){4-6}
Class & ROI & $\Delta$ & Control & ROI & $\Delta$\\
\midrule
AAo & 80.35 & +1.79 & 52.81 & 53.41 & +0.60\\
DAo & 77.69 & +0.56 & 56.45 & 56.92 & +0.48\\
LA & 79.20 & $-1.03$ & 41.37 & 39.07 & $-2.30$\\
LV & 82.82 & $-0.29$ & 42.22 & 41.16 & $-1.07$\\
RA & 86.33 & $-0.66$ & 52.27 & 51.32 & $-0.94$\\
RV & 82.78 & +0.97 & 40.48 & 42.20 & +1.72\\
MPA & 83.12 & +1.64 & 49.23 & 51.18 & +1.95\\
\midrule
LPA$\star$ & 75.29 & $-0.21$ & 52.91 & 53.53 & +0.62\\
RPA$\star$ & 75.68 & +0.71 & 49.07 & 49.73 & +0.66\\
SVC$\star$ & 74.32 & +0.69 & 55.99 & 57.14 & +1.15\\
Trachea$\star$ & 74.13 & +0.59 & 62.21 & 62.65 & +0.45\\
\midrule
Mean, targeted & 74.86 & +0.45 & 55.05 & 55.76 & $\mathbf{+0.72}$\\
Mean, non-targeted & 81.76 & +0.43 & 47.83 & 47.89 & +0.06\\
\bottomrule
\end{tabular}
\end{table}

\subsection{Per-Structure Confusion Analysis}
To localize the remaining errors of \method{}, we compute a pixel-level confusion matrix on the test split, summing over the five seeds and normalizing by row (Fig.~\ref{fig:confusion}); each diagonal entry is therefore the recall for one structure. Recall is high for the four chambers and the two aortic segments, with a minimum of $77.1\%$ and \revise{maximum} of $85.6\%$, and most residual errors are misses to background rather than confusions between structures: $10.9\%$ to $23.3\%$ of true-structure pixels are predicted as background depending on the class, with almost no mass outside the tridiagonal band. Recall is lowest for the small vessels, with the MPA at $47.8\%$, the SVC at $74.9\%$, and the LPA at $75.8\%$.

The dominant inter-structure confusion involves the pulmonary artery pair: $29.2\%$ of the true main-pulmonary-artery pixels are predicted as LPA, whereas the LPA itself keeps $75.8\%$ recall and loses most of its remaining pixels to background ($21.1\%$), with only $0.5\%$ flowing back to MPA. Along the shared MPA-LPA border, the Refiner reassigns a few pixels from the MPA to the LPA, so recall drops for one class and rises for the other while the background is unaffected.

\setcounter{figure}{3}
\begin{figure*}[!t]\centering\includegraphics[width=0.90\textwidth]{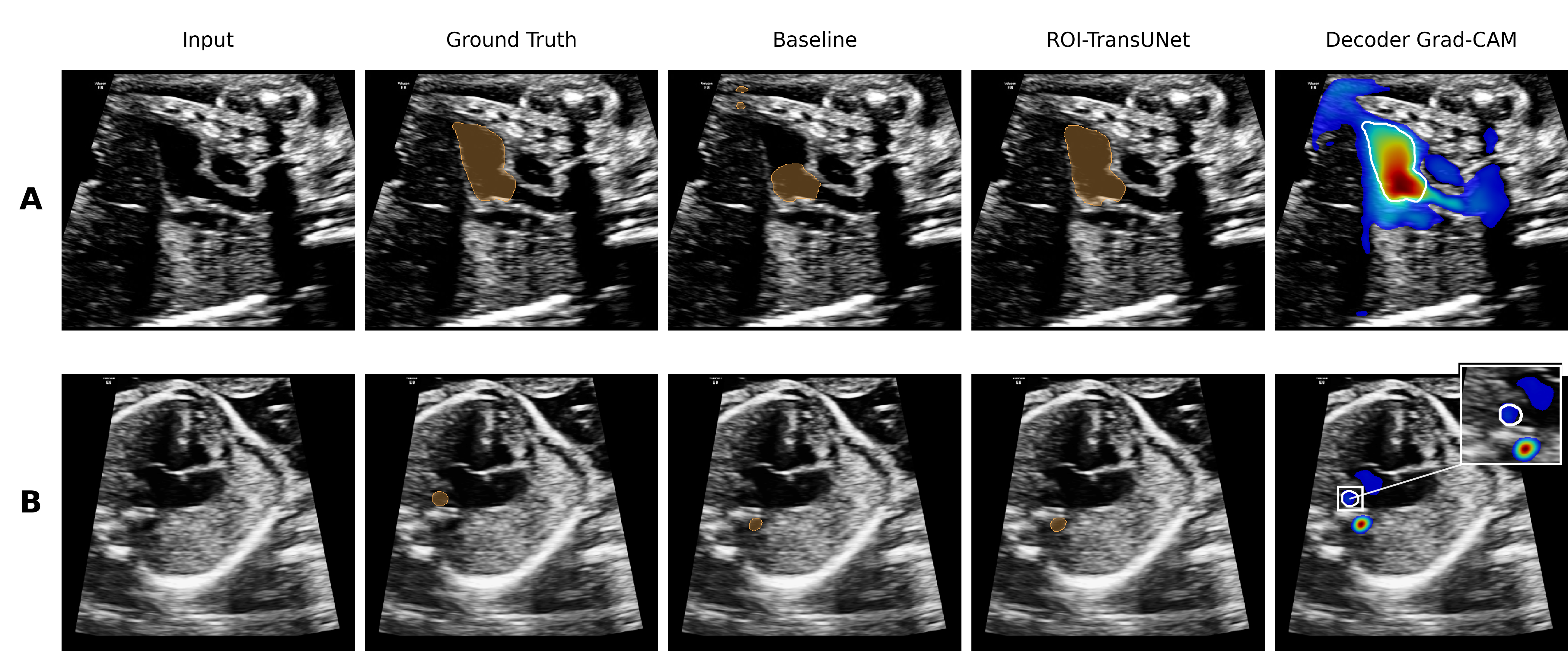}
\caption{Example of a successful (A) and a failure (B) case of the model targeting the ventricle and DAo anatomical structures, respectively. The translucent orange color denotes the segmentation masks across the Ground Truth, Baseline, and \method{} columns. The rightmost column shows the decoder Grad-CAM, where warmer colors (red) represent higher attribution, and colder (blue) represent lower attribution; the white region illustrates the prediction mask from our \method{}.}\label{fig:qual}\end{figure*}

\subsection{Qualitative Examples and Attribution}
Fig.~\ref{fig:qual} shows one successful and one failure case for the ROI model. In the successful case (LV, A), the baseline captures only a fragment of the ventricle ($57.7\%$ Dice), whereas the ROI prediction is contiguous and reaches $92.9\%$ Dice; in the failure case (DAo, B), the ROI model produces zero overlap despite nonempty predictions.

For attribution, we adapt Grad-CAM~\cite{selvaraju2017} to the decoder: we use the final decoder feature $D$ (immediately before the segmentation head) as the activation map, score each class by the mean logit over its predicted pixels, and form heat maps by spatially averaging the score gradients into per-channel weights followed by ReLU and per-image \revise{max} normalization (Fig.~\ref{fig:qual}). Re-running inference on the two cases reproduces the stored prediction maps for $99.79\%$ and $99.86\%$ of pixels, respectively. These heat maps show where a single checkpoint is locally sensitive; they do not provide a causal explanation or measure boundary confidence or generalization.

\setcounter{figure}{2}
\vspace{-3pt}
\begin{figure}[H]
\centering
\includegraphics[width=0.9\columnwidth]{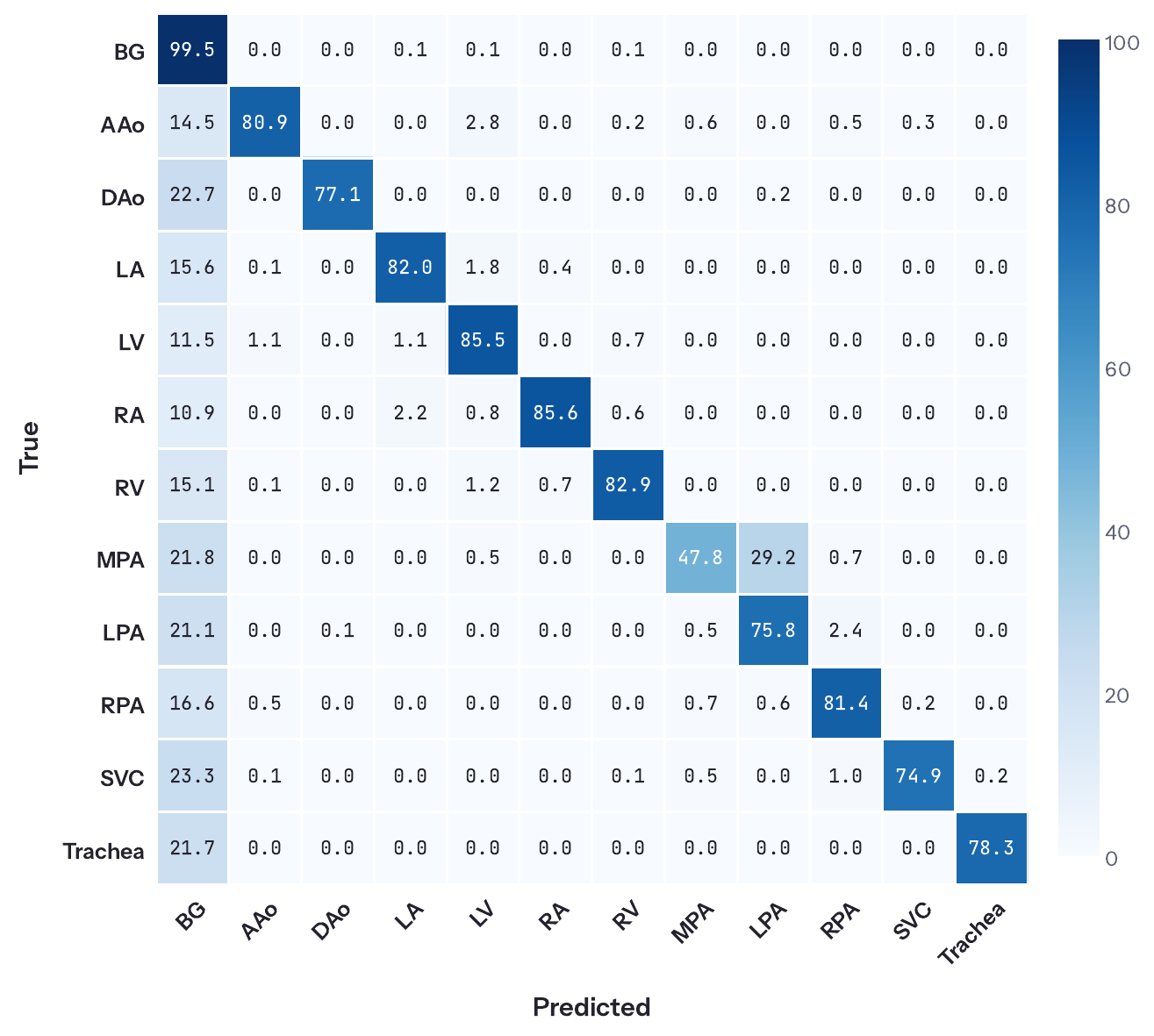}
\caption{Pixel-level confusion matrices (row-normalized \%) of \method{}, summed over five seeds. Each row sums to $100\%$, so each diagonal entry is the recall of one structure.}
\label{fig:confusion}
\end{figure}

\section{Discussion and Limitations}
The five-seed comparison shows that \method{} improves overlap, detection, boundary accuracy, and surface distances over its pretrained TransUNet baseline, and retains a $0.0431$--$0.0470$ Dice advantage over established CNN architectures under the matched protocol, while Boundary Dice is statistically indistinguishable from the strongest CNN model.

In terms of resource requirements, the refinement branch adds only $16,608$ trainable parameters (approximately $0.0157\%$) to the TransUNet backbone, so the reported gains do not stem from additional model capacity. The branch is orders of magnitude lighter than the 29M-parameter Swin-Unet, whose poor performance despite convergence on this dataset suggests that capacity alone does not help small-structure segmentation, and it adds negligible memory and inference overhead relative to the CNN baselines, which use comparably sized ResNet-50 encoders. The trade-off is that the branch depends on the coarse predictions produced by the backbone: when the backbone misses a structure entirely, as in the DAo failure case, the branch cannot recover it.

Further limitations are that nnU-Net is discussed only qualitatively, without a matched run; the data come from a single dataset without external validation; and, although we qualitatively verified that no images from the same fetus span the data splits, it cannot be fully guaranteed. \revise{As each image was annotated by a single expert, inter-annotator agreement could not be assessed; future releases will include a doubly-annotated subset.} Matched external comparators and independent validation would be needed to support stronger claims.

\section{Conclusion}
This paper presents the method \method{}, consisting of a refinement branch for detecting weak structures and a retained residual branch. We contribute to addressing the problem of segmenting small anatomical structures, such as blood vessels in the fetal heart, in ultrasound images that receive diluted training signals under the shared segmentation head, causing their boundaries to deteriorate first. \method{} \revise{achieved a $0.048$ Dice gain over the ImageNet-21K baseline, of which $0.0032$ is attributable to the ROI branch under the tuned control ($p=0.40$).} These results support our \revise{hypothesis} that reserving decoder-side residual capacity for a small set of weak structures improves segmentation of these structures without degrading the shared path.

\nolinenumbers
\bibliographystyle{IEEEtran}
\bibliography{reference}
\end{document}